\pdfoutput=1
\documentclass[11pt]{article}
\usepackage[margin=1in]{geometry}
\usepackage[T1]{fontenc}
\usepackage[utf8]{inputenc}
\usepackage{lmodern}
\usepackage{amsmath,amssymb}
\usepackage{array}
\usepackage{booktabs}
\usepackage{graphicx}
\usepackage{xcolor}
\usepackage{listings}
\usepackage[hidelinks]{hyperref}
\newcommand{\code}[1]{\nolinkurl{#1}}
\providecommand{\citep}[1]{\cite{#1}}

\title{\vspace{-1.5em}LLM Report Pseudo-Labeling for Multi-Label Knee MRI Classification:\\
Shared Errors, Bounded Student Gains, and Evaluation Pitfalls}

\author{Sanghyeok Park$^{1}$\\{\small\texttt{jakingsome@gmail.com}} \and Hyekyo Jeong$^{1}$\\{\small\texttt{hyekyojeong@gmail.com}} \and Seungchan Baek$^{1}$\\{\small\texttt{drbsc123@gmail.com}} \and Kanghoun Lee$^{1}$\\{\small\texttt{dlrkdgns1324@gmail.com}} \and Eunchan Hwang$^{1}$\\{\small\texttt{eunchanh325@gmail.com}} \and Namkug Kim$^{2,3,}$\thanks{Corresponding author (\texttt{namkugkim@gmail.com}). ORCID: \href{https://orcid.org/0000-0002-3438-2217}{0000-0002-3438-2217}.}\\{\small\texttt{namkugkim@gmail.com}}}

\date{\vspace{-0.3em}\scriptsize
$^{1}$Medical Imaging and Intelligent Reality Lab (MI2RL), Asan Medical Center, Seoul, South Korea\\
$^{2}$Department of Convergence Medicine and Institute of Digital Healthcare,\\
University of Ulsan College of Medicine, South Korea\\
$^{3}$Department of Radiology and Research Institute of Radiology,\\
University of Ulsan College of Medicine, Asan Medical Center, Seoul, South Korea
\vspace{-2.0em}}

\begin{document}
\maketitle

\begin{abstract}
Free-text radiology reports provide inexpensive supervision for imaging classifiers, and large language models (LLMs) make report-to-label conversion easy to scale. We retrospectively audit whether stronger or more elaborate report labelers (stronger models, verifiers or agentic harnesses) reliably improve downstream image models in the RSNA 2026 Knee Abnormality Detection challenge (4,407 knee MRI studies, 12 findings, macro ROC-AUC, 58 image-adjudicated training studies [GT58], no test reports), complemented by prospective prompt-ablation, teacher-control and multi-fold replications. Because GT58 is small, reused during development and participates in V4 validation epoch selection, and our records span three pipelines (DINOv2, RadImageNet, CoAtNet) without an unseen specialist holdout, we report bounded empirical evidence rather than a general law. First, six GT-blind LLM configurations on GT58 spanned 82.2\% to 83.8\% cell accuracy (binary macro AUC 0.800 to 0.825), with 92/696 cells (13.2\%) wrong for every labeler (77\% of typical errors). Local 4-bit Qwen3.8-27B matched proprietary models, and verifier or agentic wrappers did not cut errors (119, 121 and 123 errors; all exact McNemar $p>0.6$). Semantic-status logs show forced-binary handling of uncertain text explains at most 2/92 shared errors, and a three-arm GT-blind prompt ablation (DeepSeek-V4.1-Flash-1017) showed contrasting responses across findings: excluding small effusions cut Effusion FPs from 16 to 1 (raising Effusion binary AUC 0.652 to 0.807) while raising FNs from 0 to 12 (accuracy McNemar $p=0.70$), whereas an ordinal $\{0,1,2\}$ schema exposed 37/58 intermediate studies (22 GT+ vs.\ 15 GT$-$) and lifted macro ROC-AUC from 0.812 to 0.843 (Effusion 0.652 to 0.760; MCL 0.929 to 0.969) while leaving Synovitis flat (0.676 vs.\ 0.680). Second, in a 7-arm $\times$ 3-seed DINOv2 matrix (21 runs), teacher soft AUC spanned 0.0037 (0.8883 to 0.8920; $n=7$, Spearman $\rho=-0.41$, exact $p=0.39$). Adding a forced-binary fourth source lowered non-GT58 entropy from 0.344 (base) to between 0.293 and 0.306 nats (three $K=4$ arms): 3-source temperature matching reached 54\% of \emph{combined}'s 3-seed point gain ($+0.0079$ vs.\ $+0.0146$), a redundant fourth source without Qwen reached 90\% ($+0.0131\pm 0.0059$; difference $+0.0015\pm 0.0051$, study-bootstrap CIs crossing zero in all 3 seeds), and \emph{combined} missed its $+0.01$ gate on seed 3 ($+0.0070$). Third, report-label refinements failed gates in RadImageNet/DINOv2; in CoAtNet, whose training labels were LLM reads of MRI montages together with the report rather than report-only labels, replacing a two-read average with a single read stayed within $\pm 0.005$ ($-0.0013$, $-0.0006$ on weak references R and P). Fourth, an apparent pooled out-of-fold gain came solely from cross-fold pairs. Prompts, rules, analysis code and aggregate JSONs are on GitHub; challenge data remain under RSNA/Kaggle terms.
\end{abstract}

\section{Introduction}

Many public imaging datasets rely on labels extracted from radiology reports~\citep{wang2017chestxray8,irvin2019chexpert,johnson2019mimiccxr}, whereas knee MRI classifiers have mostly been trained on a few findings with curated labels~\citep{bien2018mrnet}. Rule-based labelers such as NegBio~\citep{peng2018negbio} and the CheXpert labeler~\citep{irvin2019chexpert} were followed by learned labelers~\citep{smit2020chexbert}, and general-purpose LLMs now extract structured findings from free text with little task-specific engineering~\citep{adams2023gpt4,mukherjee2023vicuna}. In practice, this encourages treating report-label accuracy as a primary lever: spend more compute on a stronger model, a verification pass or a multi-step agent, and expect downstream image models to improve proportionally.

Two structural factors complicate that expectation. First, a clinical report is not identical to an image-based reference standard. In challenges such as RSNA 2026 Knee Abnormality Detection, official reference labels are adjudicated directly from the MRI images, whereas clinical reports reflect one radiologist's narrative emphasis, threshold for mentioning minor findings, and terminology. Even a labeler faithful to the report text can disagree with image-adjudicated labels, and prompt wording choices (such as whether small effusions count as positive) can add systematic threshold shifts. Second, weak-supervision outcomes depend on noise structure, label calibration and source correlation~\citep{natarajan2013noisy,northcutt2021confident,song2022survey,dawid1979,ratner2017snorkel,krogh1995ensemble}, not solely on marginal binary accuracy.

We examine these issues through a retrospective audit of our participation in the RSNA 2026 Knee Abnormality Detection challenge, complemented by three prospective follow-up studies: a GT-blind three-arm prompt ablation, a 7-arm by 3-seed teacher-control expansion in DINOv2, and a three-fold, two-seed CoAtNet relabeling replication. The setting covers 12 heterogeneous findings across 4,407 multi-sequence knee MRI studies, only 58 image-adjudicated training studies (GT58), and image-only test inference. Because our challenge records were generated sequentially across three image pipelines (DINOv2, RadImageNet and CoAtNet) and lack an unseen specialist-adjudicated holdout, we keep failed and null runs alongside positive screens, quantify statistical uncertainty and confounding explicitly, and avoid claiming universal laws beyond the observed data.

\paragraph{Contributions.}
\begin{enumerate}
\item \emph{Shared-error, semantic-status, and prompt-ablation audit of LLM report labelers} (Section~\ref{sec:labelers}): Across six GT-blind LLM configurations on GT58, 77\% of a typical labeler's errors are shared by every configuration. We bridge binary accuracy and ROC-AUC on GT58, show via semantic-status logs that forced-binary resolution of uncertain text explains at most 2 of 92 shared errors, and run a follow-up three-arm prompt ablation on an additional locally served model (\code{DeepSeek-V4.1-Flash-1017}) that shows contrasting responses across findings (Synovitis flat at 0.676 vs.\ 0.680 AUC versus prompt-sensitive severity overlap in Effusion and MCL, where ordinal $\{0,1,2\}$ extraction raises macro AUC from 0.812 to 0.843). We also document that locally served 4-bit Qwen3.8-27B matched proprietary models, while verifier and agentic wrappers did not reduce errors.
\item \emph{Controlled 7-arm, 3-seed teacher-mixture screen} (Section~\ref{sec:factorial}): Expanding the initial four-arm, two-seed DINOv2 screen to 7 arms across 3 seeds (21 five-fold runs) probes whether apparent mixture gains require cross-family source diversity rather than target entropy shifts or ensemble size. Teacher soft-label AUC spanned only 0.0037 with nonsignificant rank correlation ($n=7$, Spearman $\rho=-0.41$, exact $p=0.39$). Adding forced-binary fourth sources lowered rather than raised non-GT58 target entropy; pure 3-source temperature matching reached 54\% of \emph{combined}'s 3-seed point gain, a redundant fourth source without Qwen reached 90\% (highest teacher AUC, though nearly tied with \emph{base} at 0.8920 vs.\ 0.8919; mean difference $+0.0015\pm 0.0051$), and \emph{combined} missed its $+0.01$ gate on seed 3.
\item \emph{Bounded downstream transfer across challenge pipelines} (Section~\ref{sec:transfer}): In RadImageNet and DINOv2, exact-head confirmation of the combined teacher, reliability and coincidence weighting, and a distilled student whose target mixed a Qwen report teacher at 15\% weight failed their gates on GT58, and a leaderboard blend test lowered the public score by 0.003. In CoAtNet, whose training labels were LLM reads of MRI montages together with the report text rather than report-only labels, a matched 888-study comparison of a single read against a two-read average, replicated over three folds and two seeds, stayed within $\pm 0.005$ macro AUC on two weak held-out references.
\item \emph{Diagnostic decomposition of evaluation pitfalls and open methodological release} (Section~\ref{sec:pitfalls} and Appendix~\ref{app:release}): We decompose pooled out-of-fold AUC into within-fold and cross-fold pairs to expose a spurious relabeling gain, summarize an evaluation checklist for small reused gold sets, and publicly release verbatim prompts, deterministic label rules, analysis code and aggregate summaries on GitHub.
\end{enumerate}

\section{Setting, Pipelines, and Governance}
\label{sec:setting}

\paragraph{Task and data.}
The RSNA 2026 Knee Abnormality Detection challenge~\citep{rsna2026knee} asks for study-level probabilities of 12 findings: anterior cruciate ligament (ACL) and medial collateral ligament (MCL) injury, medial and lateral meniscal tear, medial, lateral and patellofemoral (PF) osteoarthritis (OA), effusion, synovitis, Baker's cyst, bone contusion and fracture. The competition metric is the unweighted mean of per-finding ROC-AUC (macro AUC). Our training split contains 4,407 studies (24,371 series) with one multilingual free-text report per study. Official image-adjudicated labels exist for only 58 training studies (GT58); according to the host's clarification, competition reference labels were assigned from image review by two readers and an adjudicator.\footnote{Kaggle competition discussion \#733491; the host also confirmed that test studies have no reports (\#734118) and stated that, for purposes of the competition, submitting competition data to an external LLM or API for inference (for example, extracting labels from reports) would not by itself be treated as prohibited private sharing, provided that the service is reasonably accessible to all participants, of minimal cost, and used in compliance with the competition rules and the service's terms of use (\#733965).} Test-time inference is image-only. Positive prevalence in GT58 ranges from 9/58 (MCL) to 35/58 (Effusion).

\paragraph{Heterogeneous challenge pipelines and splits.}
Because this study audits sequential challenge experiments rather than a single pre-planned benchmark, different sections use different student architectures, fold structures and references. Table~\ref{tab:pipelines} maps every experiment block so cross-section boundaries remain explicit. Throughout, studies sharing identical normalized report text were kept in the same fold; patient identifiers were unavailable, so fold disjointness does not guarantee patient-, site- or time-level independence. Because architecture, fold count, GT58 handling and evaluation reference differ across blocks, results from different rows of Table~\ref{tab:pipelines} are not directly comparable across pipelines; Section~\ref{sec:limitations} and Appendix~\ref{app:followup} specify the single-pipeline confirmatory design needed to unify them.

\begin{table}[t]
\centering
\caption{Summary of experimental blocks audited in this paper. Different stages of the challenge used distinct student pipelines, splits, GT58 handling and evaluation references; cross-block comparisons are therefore descriptive rather than matched across architectures.}
\label{tab:pipelines}
\scriptsize
\setlength{\tabcolsep}{3.5pt}
\begin{tabular}{>{\raggedright\arraybackslash}p{2.35cm}>{\raggedright\arraybackslash}p{2.4cm}>{\raggedright\arraybackslash}p{1.65cm}>{\raggedright\arraybackslash}p{2.05cm}>{\raggedright\arraybackslash}p{1.95cm}>{\raggedright\arraybackslash}p{1.35cm}>{\raggedright\arraybackslash}p{1.9cm}}
\toprule
Block (Sec.) & Model / task & Split & GT58 role & Reference & Seeds & Checkpoint \\
\midrule
Labeler audit (Sec.~\ref{sec:labelers}) & 6+1 LLM labelers + 3-arm ablation & 58 studies (696 cells) & Blind evaluation only & GT58 (binary / ordinal) & 1 (+1 Qwen repeat) & n/a \\
V4 factorial + controls (Sec.~\ref{sec:factorial}) & DINOv2-S/14 MIL (1 block unfrozen), 7 arms & 5-fold (4,407) & Overwrites teacher (train + val BCE) & GT58 OOF & 3 (21 runs) & Min val masked BCE \\
V5 exact head (Sec.~\ref{sec:transfer}) & RadImageNet R50 head + DINOv2 blend & 5-fold (4,407) & Overwrites train rows (wt 3) & GT58 OOF & 2 & Fixed V1 head recipe \\
V6 weighting (Sec.~\ref{sec:transfer}) & DINOv2-S/14 MIL (same as V4) & 5-fold (4,407) & Excluded from train folds & GT58 OOF & 1 & Fixed epoch 12 \\
V2 student / blend (Sec.~\ref{sec:transfer}) & V2 Qwen15 student (OOF); V1+10\% V2 (LB) & 5-fold / LB & Development + LB test & GT58 OOF, LB & 1 & Best OOF + submitted \\
CoAtNet v5/v6 (Sec.~\ref{sec:transfer},~\ref{sec:pitfalls}) & CoAtNet dense bag; image-and-report LLM labels & 3-fold (4,349) & Excluded from train folds & Weak R, P; LB & 1 & Best on P; fixed ep.\ 24 \\
CoAtNet 888 repl.\ (Sec.~\ref{sec:transfer}) & CoAtNet dense bag (matched pair); image-and-report LLM labels & 3-fold (4,349) & Excluded from train folds & Weak R, P & 2 & Fixed epoch 24 \\
\bottomrule
\end{tabular}
\end{table}

\paragraph{References and absence of an independent clinical holdout.}
We use three references and keep them separate throughout, while emphasizing that \emph{none is an unseen clinical validation cohort}:
\begin{itemize}
\item \emph{GT58} is image-adjudicated but very small ($n=58$, with as few as 9 positives for MCL) and was reused repeatedly during the challenge for prompt refinement, label-rule development and model screening. Because adaptive reuse introduces selection and leakage bias~\citep{dwork2015reusable,cawley2010overfitting}, GT58 is treated strictly as internal development evidence.
\item \emph{R} and \emph{P} are weak references over the 4,349 non-GT58 studies used in the team CoAtNet pipeline: R binarizes the team's v5 soft training labels at 0.5 (LLM reads of MRI montages together with the report text; Section~\ref{sec:transfer}), and P binarizes a fixed LLM report-label table at 0.5. R is circular with the v5 control label family, and P was also used for best-epoch selection. Neither represents clinical truth.
\item \emph{Public leaderboard (LB)} scores reflect an external hidden test subset but suffer from 0.001 rounding precision and repeated adaptive submission during the challenge.
\end{itemize}
An independent, never-reused specialist image-adjudicated holdout (e.g., 100 to 200 studies) was not available in this audit and remains the primary prerequisite for external clinical claims.

\paragraph{Experimental governance and meaning of pre-specification.}
Throughout this manuscript we distinguish \emph{locally pre-specified} protocols from formal external preregistration. None of the experiments were deposited in a public registry (such as OSF or ClinicalTrials.gov). Instead, for V4, V5, V6 and the CoAtNet replication, we authored local contract files (\code{RUN_CONTRACT.md}, \code{CONTRACT.json}) with SHA-256 input manifests, promotion gates and stop rules \emph{before} launching the corresponding training jobs, and we preserved failed and stopped runs in an internal ledger (\code{EXPERIMENT_LEDGER.csv}, available on request). For the CoAtNet 888-study replication, the $\pm 0.005$ macro-AUC equivalence margin was fixed \emph{after} observing the initial fold-0 result (seed 2026) and \emph{before} training the five remaining fold-by-seed cells; those five new cells therefore carry the prospective confirmatory weight, whereas fold 0 is retrospective.

\section{LLM Report Labelers: Shared Errors, Wrappers, and Prompt Confounders}
\label{sec:labelers}

\paragraph{Labelers.}
We compared six GT-blind configurations completed before reference labels were joined. Each converted the 58 GT58 reports into forced-binary labels for the 12 findings: (1) a proprietary OpenAI model, GPT-5.6 Sol, with a semantic prompt (``Commercial LLM'')\footnote{Run by a co-author through the OpenAI Codex service on 2026-08-27 using GPT-5.6 Sol at highest reasoning effort, as documented by that co-author; the run record stores the prompt version but not the model identifier.}; (2) GPT-OSS-120B~\citep{openai2025gptoss}; (3) Qwen3.8-27B with Unsloth NVFP4 weights served locally via vLLM 0.28.0 with DFlash2 at low reasoning effort; (4) an independent repeat of the same local Qwen3.8-27B deployment at low reasoning effort and temperature 0; (5) a parent/child agent harness in which a GPT-5.6 Sol parent session dispatched each report to a GPT-5.6 Luna child and could revise its output (the parent changed 4 of 696 cells); and (6) GPT-5.6 Luna alone.\footnote{GPT-5.6 Sol and GPT-5.6 Luna were accessed through the OpenAI Codex service (\code{gpt-5.6-sol}, \code{gpt-5.6-luna}) on 2026-08-30.} Two additional GT-blind configurations on the exact same blind inputs served as controlled within-model comparisons: Luna followed by an independent Sol full-report verification pass (``Luna + Sol verify''), and Qwen3.8-27B at medium reasoning effort (accuracy 0.826 vs.\ 0.829 for low effort; 8 differing cells, exact McNemar $p=0.73$). All runs received identical study-ID and report inputs and were hashed before joining GT58. The Qwen prompt was adapted from a public community approach~\citep{kagglesteven}; verbatim prompts for Qwen, Luna/Sol-verify and the Sol-orchestrated harness are provided in Appendix~\ref{app:prompts}.

\paragraph{Agreement across models and bridging accuracy to ROC-AUC.}
Cell accuracy across the six primary configurations spanned 0.822 to 0.838 (Table~\ref{tab:labelers}). To align units with the ROC-AUC metric used for soft teachers and image students in Sections~\ref{sec:factorial} and~\ref{sec:transfer}, Table~\ref{tab:labelers} also reports binary macro AUC (equivalent to macro balanced accuracy for 0/1 predictions), which ranged from 0.800 to 0.825. The six labelers produced identical calls on 639 of 696 cells (91.8\%), with mean pairwise agreement 96.5\% (range 94.4\% to 98.3\%). Majority voting gave 0.830 accuracy, within one cell of the median single labeler (0.829, difference $+0.0014$); converting the six binary votes into a continuous vote fraction (0/6 to 6/6) raised GT58 macro AUC to 0.842 by introducing tie-breaking granularity on the 57 disagreeing cells. Even an oracle selecting whichever of the six labelers was correct on every cell reached only 0.868 accuracy. The locally served 4-bit quantized Qwen3.8-27B model achieved accuracy and binary macro AUC comparable to the proprietary models (0.829 and 0.838 accuracy; 0.817 and 0.825 binary macro AUC versus 0.823 to 0.829 accuracy and 0.812 to 0.818 binary macro AUC), indicating that reports need not leave local hardware to achieve comparable report-extraction performance in this task.

\begin{table}[t]
\centering
\caption{Six GT-blind LLM report labelers against the 58 image-adjudicated studies (696 cells). Accuracy is overall cell accuracy; Sensitivity, Specificity, F1 and Binary AUC (macro balanced accuracy) are averaged over the 12 findings. Vote fraction scores each cell by the fraction of the six labelers predicting 1.}
\label{tab:labelers}
\small
\begin{tabular}{lccccc}
\toprule
Labeler & Accuracy & Sensitivity & Specificity & F1 & Macro AUC \\
\midrule
Commercial LLM & 0.829 & 0.801 & 0.826 & 0.747 & 0.813 \\
GPT-OSS-120B & 0.822 & 0.775 & 0.824 & 0.732 & 0.800 \\
Qwen3.8-27B (NVFP4, low) & 0.829 & 0.810 & 0.823 & 0.751 & 0.817 \\
Qwen3.8-27B (NVFP4, low repeat) & \textbf{0.838} & 0.819 & \textbf{0.832} & \textbf{0.764} & \textbf{0.825} \\
Agent harness (Sol$\rightarrow$Luna) & 0.823 & \textbf{0.833} & 0.804 & 0.750 & 0.818 \\
Luna only & 0.829 & 0.793 & 0.830 & 0.744 & 0.812 \\
\midrule
Majority vote (6, binary) & 0.830 & n/a & n/a & n/a & n/a \\
Vote fraction (6, soft 0/6 to 6/6) & n/a & n/a & n/a & n/a & 0.842 \\
Oracle (any labeler correct) & 0.868 & n/a & n/a & n/a & n/a \\
\bottomrule
\end{tabular}
\end{table}

\begin{figure}[t]
\centering
\includegraphics[width=0.48\linewidth]{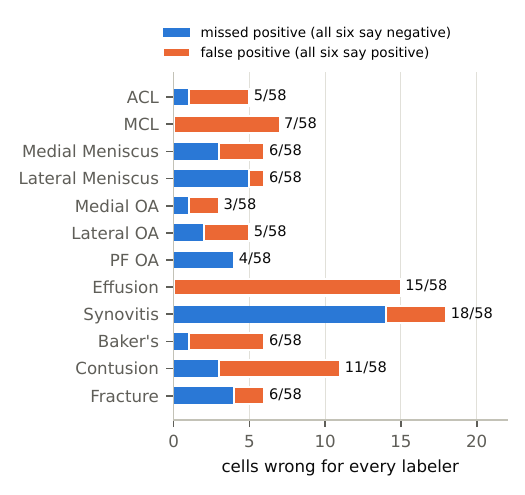}
\caption{Cells wrong for all six LLM labelers, per finding (58 studies each). Blue: image reference positive, all labelers negative. Orange: image reference negative, all labelers positive. Generated by \texttt{figures/make\_figures.py} from \texttt{analysis/shared\_error\_summary.json}.}
\label{fig:shared}
\end{figure}

\paragraph{Shared errors and directional patterns.}
Ninety-two cells (13.2\%) were wrong for all six labelers; because a typical labeler made 119 errors, 77\% of its mistakes were shared with every other configuration (Figure~\ref{fig:shared}). On four findings (MCL, Effusion, Synovitis and Baker's cyst), all six labelers achieved nearly or exactly identical sensitivity and specificity. Shared errors were strongly directional within findings: Effusion shared errors were exclusively false positives (15/58, capping specificity at 0.30 to 0.35), Synovitis shared errors were predominantly missed positives (14/18 false negatives, capping sensitivity at 0.48), and MCL shared errors were exclusively false positives (7/58). Disagreements among labelers concentrated instead in PF OA (16 disagreeing cells), Fracture (9) and Contusion (8).

\paragraph{Separating forced-binary rules from prompt and reference definitions.}
A critical reviewer question is whether the 92 shared errors reflect an immutable report-to-image ceiling, or instead artifacts of (a) forced-binary discretization of uncertain report language, (b) shared prompt severity definitions (especially for Effusion), or (c) inter-reader criteria in GT58 itself. We can test mechanism (a) directly using the sealed detailed outputs of the three configurations that recorded per-cell \code{semantic_status} (\code{positive}, \code{negative}, \code{uncertain}, \code{not_mentioned}, \code{conflict}) alongside \code{hard_label} and \code{probability} (\code{analysis/reviewer_response_diagnostics.py}):
\begin{itemize}
\item \emph{Forced-binary handling of uncertain text is negligible.} Luna only marked 29 of 696 cells as \code{uncertain} (15 forced to 1: 8 false positives, 7 true positives). Setting all \code{uncertain} cells to 0 changed overall accuracy from 0.829 to 0.830 (+0.0014), and abstaining on them raised accuracy only to 0.838. Luna + Sol verify marked 37 \code{uncertain} cells (18 forced to 1: 9 false positives, 9 true positives); setting them to 0 left accuracy unchanged (0.826), and abstaining gave 0.838. Across the 92 shared errors, only 2/92 (Luna only), 1/92 (Luna + Sol verify) and 0/92 (Agent harness) were tagged \code{uncertain}.
\item \emph{Finding-level semantic breakdown.} For Synovitis, 14 of 18 shared errors were tagged \code{not_mentioned} by all three runs, a model-assigned status consistent with synovitis identified by image readers rather than explicitly mentioned in reports (though not radiologist-verified). For Effusion, 14/15 (Luna only, Luna + Sol verify) and 15/15 (Agent harness) shared false positives were tagged definite \code{positive} (zero \code{uncertain}); for MCL, 7/7 shared false positives were tagged definite \code{positive}. In the Agent harness, the only run whose prompt strictly enforced \code{hard_label = 1} iff \code{probability} $\ge 0.5$ (0/696 polarity violations, versus 232/437 and 67/439 negative-label polarity violations in the unconstrained Luna and Luna+Sol JSON outputs), all 15 shared Effusion false positives received \code{probability = 0.99}. Sweeping the Effusion probability threshold from 0.50 to 0.95 did not remove a single false positive (16 FPs throughout), and continuous probability AUC matched binary AUC (0.818 vs.\ 0.818 macro; 0.652 vs.\ 0.652 for Effusion).
\item \emph{Prompt-threshold and graded-severity ablation (DeepSeek-V4.1-Flash-1017).} Inspection of our verbatim prompts (Appendix~\ref{app:prompts}) revealed that the Qwen prompt explicitly instructed labelers to mark ``definite small effusion'' as positive, while the Luna and Harness prompts defined Effusion simply as ``joint effusion'' without excluding trace or physiological fluid. To test directly whether the Effusion false positives and broader shared errors were sensitive to prompt wording or forced binarization, we ran a GT-blind three-arm ablation on the exact same 58 reports (zero report text stored; identical input SHA-256) using an additional locally served model (\code{DeepSeek-V4.1-Flash-1017}, temperature 0, concise-reasoning system prompt; \code{analysis/run_dgx_prompt_ablation.py}, \code{analysis/prompt_ablation_summary.json}): (1) \emph{baseline\_qwen}, using the verbatim Qwen user instruction block; (2) \emph{strict\_effusion}, changing only the Effusion line in the user block to require moderate or large pathologic effusion while excluding trace, minimal, tiny, small or mild fluid; and (3) \emph{graded\_3level}, replacing forced binary $\{0,1\}$ with an ordinal $\{0,1,2\}$ scale (0 = absent/physiologic, 1 = trace/small/mild/uncertain, 2 = definite moderate/large/pathologic; Appendix~\ref{app:prompts}).

Table~\ref{tab:prompt_ablation} summarizes the results. First, \emph{baseline\_qwen} reproduced the six-configuration profile on this additional local model (0.832 cell accuracy, 0.812 binary macro AUC, Effusion 16 FP / 0 FN, specificity 0.304). Second, \emph{strict\_effusion} confirmed that Effusion's all-FP pattern was prompt-sensitive: Effusion false positives dropped from 16 to 1 (specificity 0.304 to 0.957, raising Effusion binary AUC from 0.652 to 0.807, the highest Effusion AUC among the three arms), while false negatives jumped from 0 to 12 (sensitivity 1.000 to 0.657), leaving paired Effusion accuracy (0.724 to 0.776; 15 improved vs.\ 12 degraded, exact McNemar $p=0.70$) and 696-cell accuracy (0.832 to 0.836; 117 to 114 errors, $p=0.74$, treating cells as independent) statistically unchanged. Although only the Effusion prompt line changed, 8 non-Effusion cells also shifted (4 improved, 4 degraded; notably Contusion TP 14 to 16, contributing $+0.0044$ of the $+0.0142$ macro AUC shift alongside $+0.0129$ from Effusion and $-0.0030$ across the remaining 10 findings, each component rounded independently), which could reflect prompt-context effects or run-to-run nondeterminism (not separated without a repeat run, and comparable in magnitude to Qwen's 12-cell repeat shift). Third, \emph{graded\_3level} showed why a single binary threshold trades Effusion FPs for FNs: 37 of 58 studies (63.8\%) fell into level 1 (``small/mild''), splitting 22 GT58-positive versus 15 GT58-negative (59.5\% positive, matching overall prevalence 35/58 = 60.3\%), whereas level 0 (0 GT+ / 7 GT$-$) and level 2 (13 GT+ / 1 GT$-$) separated cleanly. Retaining ordinal $\{0,1,2\}$ scores added tie-breaking granularity (analogous to vote-fraction AUC above) and lifted threshold-free ROC-AUC for Effusion (0.652 to 0.760; 2,000-draw percentile study bootstrap $+0.107$ $[+0.030, +0.188]$ vs.\ graded $\ge 1$, computed in \code{eval_dgx_prompt_ablation.py}) and across all 12 findings (0.812 to 0.843, $+0.032$; MCL 0.929 to 0.969, ordinal 95\% interval $[0.925, 1.000]$ overlapping baseline, while binarizing MCL at $\ge 2$ cut MCL FPs from 7 to 2, accuracy 0.879 to 0.948, F1 0.720 to 0.842). By contrast, Synovitis remained essentially flat (0.676 binary vs.\ 0.680 ordinal AUC; 14/27 GT58 positives not captured). These single-model outputs show contrasting patterns behind the 92/696 shared-error floor: findings rarely surfaced by any prompt (Synovitis) versus prompt-sensitive severity overlap (Effusion, MCL), where level 1 carries little binary separation. Separating GT58 inter-reader criteria from true report-image divergence inside that level-1 band still requires multi-reader image adjudication on a larger holdout.
\end{itemize}

\begin{table}[t]
\centering
\caption{GT-blind three-arm prompt ablation on the 58 GT58 reports using locally served \texttt{DeepSeek-V4.1-Flash-1017} (temperature 0; 696 cells). ``Macro AUC'' is binary macro AUC for binary arms and threshold-free ordinal $\{0,1,2\}$ macro ROC-AUC for \emph{graded\_3level} (ordinal). Effusion counts show FP/FN out of 23 GT$-$ / 35 GT+ studies. Generated by \texttt{analysis/eval\_dgx\_prompt\_ablation.py}.}
\label{tab:prompt_ablation}
\footnotesize
\setlength{\tabcolsep}{4pt}
\begin{tabular}{lccccccc}
\toprule
Prompt arm & Acc. & Errors & Macro AUC & Eff.\ FP/FN & Eff.\ AUC & MCL AUC & Syn.\ AUC \\
\midrule
\emph{baseline\_qwen} (binary) & 0.832 & 117 & 0.812 & 16 / 0 & 0.652 & 0.929 & 0.676 \\
\emph{strict\_effusion} (binary) & 0.836 & 114 & 0.826 & 1 / 12 & \textbf{0.807} & 0.929 & 0.676 \\
\emph{graded\_3level} (bin.\ $\ge 1$) & 0.812 & 131 & 0.811 & 16 / 0 & 0.652 & 0.908 & 0.676 \\
\emph{graded\_3level} (bin.\ $\ge 2$) & 0.816 & 128 & 0.779 & 1 / 22 & 0.664 & 0.924 & 0.616 \\
\emph{graded\_3level} (ordinal $\{0,1,2\}$) & n/a & n/a & \textbf{0.843} & n/a & 0.760 & \textbf{0.969} & 0.680 \\
\bottomrule
\end{tabular}
\end{table}

\paragraph{Does the harness matter?}
To separate the wrapper from the base model, we compared three GT-blind configurations built on GPT-5.6 Luna (Luna alone, Luna + Sol verify, and the Sol-orchestrated harness) alongside the Qwen repeat and Qwen medium-effort runs (Table~\ref{tab:harness}). Each added wrapper layer yielded slightly more errors (119, 121 and 123), with all exact two-sided cell-level McNemar $p > 0.6$ (note that 696-cell McNemar tests treat the 12 findings within a study as independent). The Sol verifier corrected 0 of the 92 shared errors. In the orchestrated harness, the Sol parent revised only 4 cells, yet final outputs differed from Luna alone in 34 cells with 20 more positive calls, showing that invocation context changed predictions more than parent review. With 12 to 36 discordant cells, GT58 can detect only large accuracy differences (a 1.4-percentage-point gain of 10 net cells could remain nonsignificant), so these comparisons rule out large wrapper gains under the tested prompts rather than proving exact zero effect.

\begin{table}[t]
\centering
\caption{Within-model wrapper and effort comparisons on GT58 (696 cells). ``Differ'': cells where A and B disagree; ``Only A / only B'': discordant cells where only A or only B matches GT58; $p$: exact two-sided cell-level McNemar test (ignoring within-study correlation across the 12 findings). Generated by \texttt{analysis/harness\_comparison.py} and the sealed Qwen medium-effort comparison.}
\label{tab:harness}
\small
\begin{tabular}{llcccc}
\toprule
A & B & Errors (A / B) & Differ & Only A / only B & $p$ \\
\midrule
Luna + Sol verify & Luna only & 121 / 119 & 12 & 5 / 7 & 0.77 \\
Sol-orchestrated harness & Luna only & 123 / 119 & 34 & 15 / 19 & 0.61 \\
Sol-orchestrated harness & Luna + Sol verify & 123 / 121 & 36 & 17 / 19 & 0.87 \\
Qwen (low effort, repeat) & Qwen (NVFP4, low) & 113 / 119 & 12 & 9 / 3 & 0.15 \\
Qwen (medium effort) & Qwen (NVFP4, low) & 121 / 119 & 8 & 3 / 5 & 0.73 \\
\bottomrule
\end{tabular}
\end{table}

\section{Teacher-Mixture Screen and Controls (V4)}
\label{sec:factorial}

\paragraph{Original four-arm screen and added controls.}
Our initial leaderboard submission (V1; public LB 0.909) blended a public 20-member DINOv2 ensemble~\citep{kagglepilkwang} with a RadImageNet ResNet-50 frozen-feature head adapted from a public notebook~\citep{kaggleprvsiyan,mei2022radimagenet}. Its report teacher averaged three label tables shared publicly by other participants (a rule-based report parser, a Claude-family LLM and a public GPT-5.6 Sol table distinct from our Commercial LLM run in Table~\ref{tab:labelers}), with the 58 official GT58 labels overriding those rows. A distribution diagnostic on the 4,349 non-GT58 studies found that our Sol-orchestrated harness closely mirrored the public Sol table (mean per-finding Spearman 0.950, mean absolute prevalence gap 0.008), whereas Qwen differed more substantially (Spearman 0.869 to its closest source, gap 0.040). This motivated an initial four-arm screen differing only on non-GT58 rows: \emph{base} ($K=3$) = mean(parser, Claude, Sol); \emph{Sol$\rightarrow$Harness} ($K=3$) = mean(parser, Claude, Harness); \emph{+Qwen} ($K=4$) = mean(parser, Claude, Sol, Qwen); and \emph{combined} ($K=4$) = mean(parser, Claude, Harness, Qwen).

Because comparing $K=3$ against $K=4$ mixtures confounds cross-family source diversity with ensemble size and target-probability distribution shifts, we executed three prospective follow-up control arms using the identical GPU model (NVIDIA TITAN RTX), image cache, code and fold splits (\code{rules/build_entropy_matched_controls.py}), and expanded all seven arms to three independent training seeds (21 five-fold runs total, zero DICOM failures across all logged training and epoch events; \code{analysis/eval_v4_controls_and_multiseed.py}, \code{analysis/v4_controls_20261125_final.json}):\footnote{The builder also emitted an eighth untrained diagnostic table (\texttt{base\_entropy\_matched}, one-sided label smoothing, mean entropy 0.3457 nats) because one-sided smoothing could only adjust PF OA when 11 of 12 findings required sharpening.}
\begin{itemize}
\item \emph{base + temp} ($K=3$, zero new sources): applies per-finding two-sided logit temperature scaling $T_t$ to \emph{base} on non-GT58 rows so each finding matches \emph{combined}'s exact non-GT58 mean binary entropy (overall 0.303202 nats matched to 12 decimal places), preserving exact per-finding ROC ranking (teacher AUC 0.8919).
\item \emph{base + LS(0.05)} ($K=3$, zero new sources): applies classical label smoothing $0.95\,p + 0.025$ to \emph{base} on non-GT58 rows, raising mean binary entropy from 0.344 to 0.387 nats while preserving teacher AUC (0.8919).
\item \emph{redundant 4th} ($K=4$, no Qwen): averages mean(parser, Claude, Sol, Harness), adding a fourth source that closely mirrors Sol (Spearman 0.950) rather than a distinct model family; this yielded a GT58 teacher soft-label AUC of 0.8920 (practically tied with \emph{base}'s 0.8919, difference $+0.0001$) and the lowest non-GT58 entropy (0.293 nats).
\end{itemize}

The student was a 2.5D protocol-aware multiple-instance DINOv2-S/14 model~\citep{oquab2024dinov2,ilse2018attention} with one unfrozen block, 224-pixel inputs, 12 epochs, effective batch 16, and five report-hash folds. All 21 runs used the same GPU model (NVIDIA TITAN RTX), image cache, code and random seeds (20260828, 20260829, 20260830): the original 8 seed-1 and seed-2 runs executed on \code{gpu11} in September 2026, and the 13 added control and seed-3 runs executed on \code{gpu10} in November 2026 (one fold of \emph{redundant 4th} seed 1 hit the 3-hour wall limit at epoch 4 and was cleanly re-run from epoch 1 on \code{gpu10}). Each fold selected its checkpoint by minimum validation masked BCE against that arm's teacher CSV. Importantly, because official GT58 labels overrode the teacher CSV on all 58 GT58 rows, held-out validation studies were excluded from training gradients, but GT58 accounted for 58 of 4,407 validation studies overall (1.32\%), ranging from 7 to 18 studies per fold (0.81\% to 1.91\% of each validation fold; note that this is study share rather than a bound on selection bias). These labels contributed to validation masked-BCE checkpoint selection, so V4 epoch selection is not strictly independent of GT58 (unlike V6 below, which excluded GT58 and used fixed epoch 12). GT58 out-of-fold predictions were evaluated with the identical 2,000-sample paired study bootstrap. The locally pre-specified single-seed screening gate required four criteria: macro-AUC point gain $\ge +0.01$, at least 8/12 non-worse findings, no finding worse than $-0.03$, and DICOM preprocessing failures $< 1\%$; multi-seed reproduction separately required positive direction across seeds.

\begin{table}[t]
\centering
\caption{Expanded V4 teacher-mixture screen and controls (DINOv2-S/14, 5 folds, GT58 OOF, 7 arms $\times$ 3 seeds = 21 runs). $K$: number of averaged report-label sources on non-GT58 rows. Entropy: mean binary entropy (nats) over the 4,349 non-GT58 rows. Teacher AUC: continuous soft-label macro AUC against GT58 (span 0.0037). $\Delta$: student GT58 OOF macro AUC minus \emph{base} within each seed (\emph{base} absolute AUCs: 0.6902, 0.6923, 0.6815; 3-seed mean $0.6880\pm 0.0057$). Generated by \texttt{analysis/eval\_v4\_controls\_and\_multiseed.py}.}
\label{tab:factorial}
\footnotesize
\setlength{\tabcolsep}{3.8pt}
\begin{tabular}{lccccccc}
\toprule
Arm & $K$ & Entropy & Teacher AUC & Seed 1 $\Delta$ & Seed 2 $\Delta$ & Seed 3 $\Delta$ & 3-seed mean $\pm$ SD \\
\midrule
base & 3 & 0.344 & 0.8919 & 0.0000 & 0.0000 & 0.0000 & 0.0000 \\
base + LS(0.05) & 3 & 0.387 & 0.8919 & $+0.0126$ & $-0.0003$ & $+0.0037$ & $+0.0053\pm 0.0066$ \\
Sol$\rightarrow$Harness & 3 & 0.340 & 0.8892 & $+0.0163$ & $+0.0038$ & $+0.0013$ & $+0.0071\pm 0.0080$ \\
base + temp & 3 & 0.303 & 0.8919 & $+0.0166$ & $+0.0036$ & $+0.0035$ & $+0.0079\pm 0.0075$ \\
\midrule
redundant 4th (no Qwen) & 4 & 0.293 & \textbf{0.8920} & $+0.0197$ & $+0.0083$ & \textbf{+0.0113} & $+0.0131\pm 0.0059$ \\
+Qwen & 4 & 0.306 & 0.8906 & $+0.0234$ & $+0.0095$ & $+0.0069$ & $+0.0133\pm 0.0089$ \\
combined & 4 & 0.303 & 0.8883 & \textbf{+0.0240} & \textbf{+0.0128} & $+0.0070$ & \textbf{+0.0146 $\pm$ 0.0087} \\
\bottomrule
\end{tabular}
\end{table}

\begin{figure}[t]
\centering
\includegraphics[width=\linewidth]{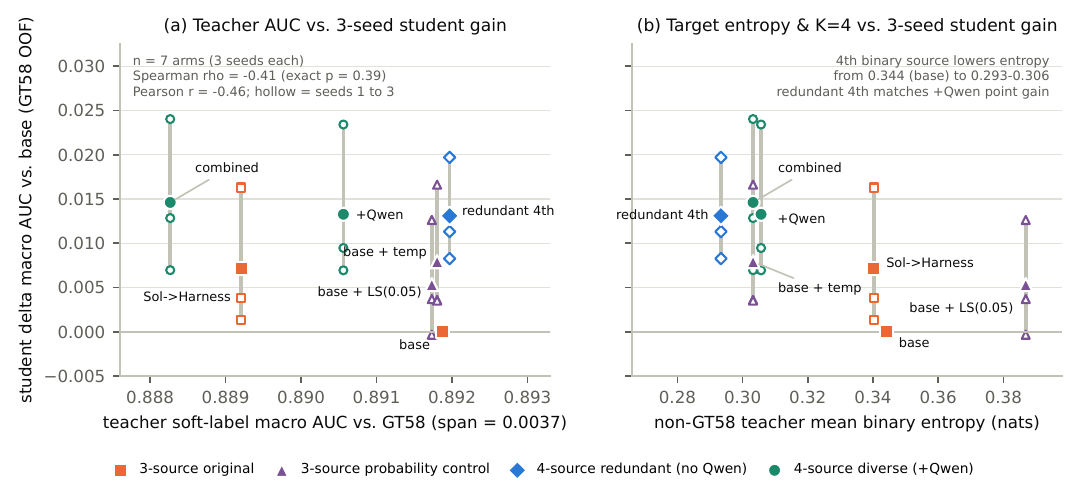}
\caption{Expanded 7-arm $\times$ 3-seed V4 DINOv2-S/14 results on GT58 OOF. (a) Teacher soft-label macro AUC vs.\ 3-seed student gain ($\Delta$ vs.\ \emph{base}): only the two monotonic-transform $K=3$ controls tied with \emph{base} at 0.89187 are offset horizontally for legibility (\emph{base + LS(0.05)} by $-0.00014$, \emph{base + temp} by $-0.00007$); \emph{base} (0.89187) and \emph{redundant 4th} (0.89197) are plotted at their true coordinates. Correlation uses unshifted values ($\rho=-0.41$, exact $p=0.39$). (b) Non-GT58 mean binary entropy vs.\ student gain: adding a forced-binary fourth source lowered entropy from 0.344 (\emph{base}) to between 0.293 and 0.306 nats (three $K=4$ arms); \emph{base + temp} and \emph{combined} share the exact same entropy (0.3032) by construction and therefore plot at the same horizontal position. Both \emph{base + temp} and \emph{redundant 4th} produced positive 3-seed point gains without adding Qwen. Hollow markers show seeds 1 to 3; filled markers show 3-seed means.}
\label{fig:teacher}
\end{figure}

\paragraph{Results: four empirical findings that bound the diversity hypothesis.}
Table~\ref{tab:factorial} and Figure~\ref{fig:teacher} show that the expanded 7-arm, 3-seed matrix probes the main confounders of the initial four-arm screen without supporting either a general inverse teacher-student law or a pure cross-family diversity claim:
\begin{enumerate}
\item \emph{Adding a forced-binary fourth source lowered rather than raised target entropy.} Contrary to the expectation that adding a fourth LLM softens training labels, mean binary entropy across the 4,349 non-GT58 rows \emph{dropped} from 0.344 nats (\emph{base}) to 0.306 (\emph{+Qwen}), 0.303 (\emph{combined}) and 0.293 (\emph{redundant 4th}). Because the three base tables already contained continuous probabilities, averaging in a fourth forced-binary column pulled confident cells closer to 0 or 1 on 11 of 12 findings (only PF OA softened, $T=1.057$; the remaining 11 findings sharpened with $T\in[0.761, 0.931]$). Matching \emph{combined}'s exact mean entropy on the 3-source \emph{base} without any new labeler (\emph{base + temp}) reached a 3-seed mean gain of $+0.0079\pm 0.0075$ (a point-estimate ratio of 54\% relative to \emph{combined}'s $+0.0146\pm 0.0087$, not a causal attribution), while direct \emph{combined} minus \emph{base + temp} remained positive in all three seeds (seed 1: $+0.0074$ $[-0.0068, +0.0240]$; seed 2: $+0.0092$ $[-0.0005, +0.0196]$; seed 3: $+0.0034$ $[-0.0118, +0.0178]$; 3-seed mean $+0.0067\pm 0.0030$, paired $t=3.90$, $p=0.060$). Classical softening in the opposite direction (\emph{base + LS(0.05)}, entropy 0.387) yielded a smaller, noisier 3-seed mean ($+0.0053\pm 0.0066$).
\item \emph{A redundant fourth source without Qwen yielded a comparable point gain.} Adding Harness alongside Sol without introducing Qwen (\emph{redundant 4th}) achieved a 3-seed mean gain of $+0.0131\pm 0.0059$ (a point-estimate ratio of 90\% relative to \emph{combined}'s $+0.0146\pm 0.0087$ and matching \emph{+Qwen}'s $+0.0133\pm 0.0089$). Direct head-to-head \emph{combined} minus \emph{redundant 4th} was $+0.0043$ $[-0.0052, +0.0143]$ (seed 1), $+0.0046$ $[-0.0025, +0.0118]$ (seed 2) and $-0.0044$ $[-0.0171, +0.0070]$ (seed 3), giving a 3-seed mean difference of $+0.0015\pm 0.0051$. Consistent with Section~\ref{sec:pitfalls}, this neither proves superiority of \emph{combined} nor proves equivalence: the 3-seed $t$-interval ($[-0.0111, +0.0141]$) cannot exclude a meaningful Qwen effect, and \emph{redundant 4th} simultaneously changes source count ($K=4$), entropy (0.293) and labeler content (adding Harness), so those factors remain entangled. Still, observing nearly the same 3-seed gain without Qwen shows that cross-family diversity was not necessary to reproduce the point gain in this screen.
\item \emph{Weak, nonsignificant teacher-student correlation across $n=7$ arms.} Across all seven arms, teacher soft-label AUC spanned only 0.0037 (0.8883 to 0.8920). Relating teacher AUC to 3-seed mean student $\Delta$ gave Pearson $r=-0.46$ and Spearman $\rho=-0.41$ (exact two-sided $p=0.39$, down from $\rho=-0.80, p=0.33$ in the initial $n=4$ screen); dropping the two monotonic-transform tied controls ($n=5$ distinct rankings) similarly gave $\rho=-0.50$ ($p=0.45$). Thus, these data do not establish an inverse teacher-student relationship. Moreover, Section~\ref{sec:labelers} measured single labelers in binary cell accuracy and binary/ordinal macro AUC, whereas Table~\ref{tab:factorial} evaluates multi-source continuous averages in soft-label ROC-AUC.
\item \emph{Seed variance remained large and \emph{combined} missed its gate on seed 3.} Across the three seeds, \emph{combined} fell from $+0.0240$ (seed 1) and $+0.0128$ (seed 2) to $+0.0070$ $[-0.0097, +0.0237]$ on seed 3 (7/12 non-worse, worst finding $-0.0319$), failing the three performance thresholds of the four-part screening gate (point gain, non-worse count and worst-finding floor, while meeting the $<1\%$ DICOM-failure threshold and retaining positive direction). Seed 3 is also the only seed where all seven arms ran concurrently on the same node (\code{gpu10}, November 2026), and there \emph{combined}'s margin over the controls was smallest (\emph{combined} minus \emph{base + temp} $+0.0034$; \emph{combined} minus \emph{redundant 4th} $-0.0044$). Likewise, \emph{+Qwen} ($+0.0069$, worst $-0.0479$) and \emph{Sol$\rightarrow$Harness} ($+0.0013$) missed the gate on seed 3, while only \emph{redundant 4th} exceeded $+0.01$ ($+0.0113$, 7/12, interval $[-0.0033, +0.0272]$). Across all six non-base arms, between-seed SD ($0.0059$ to $0.0089$) remained comparable to the mean effect sizes (with all six 3-seed $t$-intervals spanning zero), and 60 of 105 folds selected the final epoch 12 (30 epoch 11, 14 epoch 10, 1 epoch 9), leaving open whether sharper targets partly sped convergence within the 12-epoch budget.
\end{enumerate}
Because GT58 overrode the teacher CSV on training and validation folds (Section~\ref{sec:limitations}), absolute DINOv2-S/14 AUCs remained low (0.68 to 0.71), and the 13 added runs executed on \code{gpu10} twelve weeks after the original \code{gpu11} runs, these controlled results serve as bounded internal evidence rather than causal proof or clinical confirmation.

\section{Downstream Transfer Across Stronger Pipelines}
\label{sec:transfer}

We next audited whether label interventions produced measurable gains in stronger or closer-to-deployment models (Table~\ref{tab:transfer}). The RadImageNet and DINOv2 tests concern report-derived teacher labels, with two qualifications: the V2 student mixed a report teacher at 15\% weight into an image-teacher target, and the leaderboard blend row mixes predictions rather than labels. The CoAtNet tests change labels that LLMs produced from MRI montages together with the report text, so they are not report-only interventions. As documented in Table~\ref{tab:pipelines}, these tests span three distinct pipelines (RadImageNet, DINOv2 and CoAtNet) and two reference regimes (GT58 and weak references R/P), so each row should be read within its own matched comparison rather than pooled across architectures.

\paragraph{Exact-head confirmation (V5).}
V1's deployed model combined a RadImageNet~\citep{mei2022radimagenet} frozen-feature query head (confidence-weighted loss) with a public 20-member DINOv2 ensemble. Retraining this exact RadImageNet head with the \emph{combined} teacher under two seeds produced fixed-blend GT58 changes of $-0.0008$ (seed 2026; 95\% interval $[-0.0072, +0.0056]$, 7/12 non-worse) and $+0.0021$ (seed 2027), failing the pre-specified promotion gate. Furthermore, the recovered base did not reproduce the pinned V1 OOF score because V1 had been deployed from an inference-only notebook without its training RNG state.

\paragraph{Label weighting (V6).}
On the DINOv2-S/14 pipeline with GT58 excluded from every training fold and fixed epoch-12 scoring (seed 1), we tested cross-fitted per-finding reliability weighting, coincidence-based down-weighting of source disagreement, and their product against uniform weighting (0.7243). Observed deltas were $+0.0024$ $[-0.0015, +0.0062]$, $-0.0019$ $[-0.0090, +0.0052]$ and $-0.0015$ $[-0.0088, +0.0056]$; none passed the pre-specified gate, so no second seed was launched.

\paragraph{Distilled student and leaderboard blend (V2).}
Mixing our Qwen report teacher at 15\% weight into the v52 image-teacher target produced a standalone DINOv2-S/14 student (seed 1) that scored 0.7421 versus 0.7384 for the v52-only distilled student on GT58 OOF ($+0.0037$ $[-0.0089, +0.0170]$, gate failed). Separately, blending that V2 student at 10\% weight into the deployed V1 submission lowered the public leaderboard from 0.909 to 0.906 ($-0.003$); these two rows in Table~\ref{tab:transfer} evaluate distinct comparisons (standalone student OOF vs.\ V1 blend LB).

\paragraph{Team CoAtNet pipeline.}
The team's stronger three-fold CoAtNet~\citep{dai2021coatnet} pipeline trained on the 4,349 non-GT58 studies (excluding GT58 from training). Its v5 training labels were not report-only labels. The v5 label table covers all 4,407 studies of the training split, of which the 4,349 non-GT58 studies were used for CoAtNet training and validation. For each study, an LLM coding agent received per-series MRI montages (up to 24 slices per series) together with the original report text and returned a soft score for each finding; the team instruction was to judge from the images and to use the report only to locate where to look. Claude Opus 5.5 (through Claude Code) read 1,800 studies and GPT-6 Astra (through Codex) read 2,607 (4,407 in total), all with one montage prompt version, and the Claude-read scores were quantile-mapped per finding onto the distribution of the Codex-read scores before merging.\footnote{Tool and model identifiers (\code{claude-opus-5-5}, \code{gpt-6-astra}) and the prompt version are taken from the per-unit run receipts stored with the team labeling kit; the receipts do not record reasoning effort. The montage prompt version was selected with repeated reference to GT58.} Replacing v5 labels on 900 studies of the label table with the average of two GPT-6 Astra montage reads (v6only; 888 of the 900 are non-GT58 studies and therefore enter training), or applying finding-specific label rules to v5 (v6img), each scored 0.956 on the public leaderboard versus 0.955 for v5 (within 0.001 display precision). At fixed epoch 24, v6only changed OOF macro AUC by $-0.0011$ $[-0.0024, +0.0003]$ on R and $+0.0009$ $[-0.0006, +0.0026]$ on P; the rule-based v6img variants scored lower than v5 on R ($-0.0027$ and $-0.0023$, intervals excluding zero), which we do not interpret as clinical inferiority because R derives from the v5 label family.

\paragraph{Matched 888-study relabeling and three-fold, two-seed replication.}
To isolate a single label intervention inside CoAtNet, we used an initial 900-study dual-labeled set read independently in two runs by two team members with the same recorded model identifier and montage prompt version (\code{gpt-6-astra}; both runs received the MRI montages and the report text; the second run used high reasoning effort and no reasoning effort was recorded for the first; binary agreement 97.9\%; averaging crossed 0.5 in 113 of 10,800 cells across the 900 studies). After excluding 12 studies overlapping GT58, the matched training comparison replaced 888 non-GT58 studies (10,656 cells), comparing the second run alone versus the average of both runs (7,450 probability cells differed). Within each fold-by-seed cell, both arms shared identical inputs, splits, prediction order and initial parameter hashes, and completed 24 epochs. On the initial fold-0 cell (seed 2026; 2,899 train, 1,450 validation studies), fixed epoch-24 macro AUC differed by $-0.000115$ $[-0.0021, +0.0016]$ on R and $+0.000384$ $[-0.0021, +0.0027]$ on P (500 paired study resamples). Selecting each arm's ``best'' epoch on P would have compared epoch 24 against epoch 19, confounding label and training-length effects.

We then replicated this matched pair prospectively across the remaining two folds and a second seed (five new fold-by-seed cells, six cells total), fixing the analysis contract and a $\pm 0.005$ macro-AUC equivalence margin after fold 0 and before launching the five new cells. Effects were computed within each fold at fixed epoch 24, averaged across the six cells, and bracketed by 1,000 paired within-fold study resamples shared across seeds. All five new cells completed. Across all six cells, mean macro AUC changed by $-0.0013$ $[-0.0023, -0.0003]$ on R and $-0.0006$ $[-0.0018, +0.0005]$ on P; both intervals lay inside $\pm 0.005$. Unlike V4, the two seeds were closely aligned (R: $-0.0014$ vs.\ $-0.0012$; P: $-0.0010$ vs.\ $-0.0002$). On R, the second-run arm was slightly lower in all six cells (about one quarter of the margin), while on P three of six cells were positive. Thus, within this CoAtNet pipeline and relative to weak references R and P, replacing the two-run average with one run changed student macro AUC by less than 0.005.\footnote{Fold 0 (seed 2026) ran on an NVIDIA RTX A6000 and the five new cells on a Quadro RTX 8000 with identical container image, software versions and launcher; both arms of every cell ran sequentially on the same GPU in one job. The six-cell evaluator reproduces fold-0 point estimates exactly, with minor interval differences from using 1,000 instead of 500 resamples.}

\begin{table}[t]
\centering
\caption{Downstream transfer tests across challenge pipelines. Above the middle rule (RadImageNet, DINOv2), the first four rows change report-derived teacher labels or their weighting, the Qwen row mixes a report teacher at 15\% weight into an image-teacher target, and the LB row blends that student's predictions into the V1 submission rather than retraining on changed labels. Rows below the rule (CoAtNet) change LLM labels read from MRI montages together with the report text. GT58 = reused 58-study development set; R/P = weak references on held-out non-GT58 studies; LB = public leaderboard. Intervals are 95\% study-bootstrap percentile intervals conditional on the trained models (excluding seed variance). equiv.\ = entire 95\% interval lies within the $\pm 0.005$ margin set after fold 0.}
\label{tab:transfer}
\footnotesize
\begin{tabular}{p{6.1cm}lrcl}
\toprule
Comparison (pipeline) & Ref. & $\Delta$ macro AUC & 95\% interval & Gate \\
\midrule
Combined teacher, exact RadImageNet head (V5), seed 2026 & GT58 & $-0.0008$ & $[-0.0072, +0.0056]$ & fail \\
\quad same, seed 2027 & GT58 & $+0.0021$ & n/a & \\
Reliability weighting (V6, DINOv2) & GT58 & $+0.0024$ & $[-0.0015, +0.0062]$ & fail \\
Coincidence weighting (V6, DINOv2) & GT58 & $-0.0019$ & $[-0.0090, +0.0052]$ & fail \\
Qwen 15\% teacher (V2 vs.\ v52 DINOv2 student, seed 1) & GT58 & $+0.0037$ & $[-0.0089, +0.0170]$ & fail \\
V1 + 10\% V2 student blend vs.\ V1 (submitted) & LB & $-0.003$ & n/a & \\
\midrule
900-study two-run average (CoAtNet v6only), fixed ep.\ 24 & R & $-0.0011$ & $[-0.0024, +0.0003]$ & n/a \\
 & P & $+0.0009$ & $[-0.0006, +0.0026]$ & \\
\quad same, submitted & LB & $+0.001$ & n/a & \\
Second run alone vs.\ avg, 888 studies (CoAtNet, fold 0) & R & $-0.0001$ & $[-0.0021, +0.0016]$ & n/a \\
 & P & $+0.0004$ & $[-0.0021, +0.0027]$ & \\
\quad same, mean of 3 folds $\times$ 2 seeds & R & $-0.0013$ & $[-0.0023, -0.0003]$ & equiv. \\
 & P & $-0.0006$ & $[-0.0018, +0.0005]$ & equiv. \\
\bottomrule
\end{tabular}
\end{table}

\section{Evaluation Pitfalls That Nearly Produced False Conclusions}
\label{sec:pitfalls}

\paragraph{Pooled out-of-fold AUC can reward cross-fold score shifts.}
Under best-epoch selection, v6only appeared to improve pooled out-of-fold AUC on P by $+0.0020$ over v5. Because pooled AUC evaluates every positive-negative pair across folds, score-scale shifts between fold models can inflate pooled AUC without improving within-fold discrimination~\citep{airola2011auc}. Decomposing each finding's AUC into within-fold pairs and cross-fold pairs showed that, for all three relabeled candidates, the entire apparent gain came from cross-fold pairs while within-fold ranking was slightly negative (Table~\ref{tab:pooled}). Because deployment averages fold models on each test study rather than comparing different studies scored by different folds, cross-fold gains need not transfer to test performance.

\begin{table}[t]
\centering
\caption{Decomposition of the pooled out-of-fold P-reference gain over v5 (best-epoch checkpoints, 4,349 studies, 3 folds). Within/cross: AUC over positive-negative pairs from the same or different folds. Columns are averaged over findings separately and therefore do not sum to the total.}
\label{tab:pooled}
\small
\begin{tabular}{lccc}
\toprule
Candidate & Pooled $\Delta$ & Within-fold $\Delta$ & Cross-fold $\Delta$ \\
\midrule
v6only (900-study average) & +0.0020 & $-0.0003$ & +0.0032 \\
v6img full rules & +0.0011 & $-0.0014$ & +0.0024 \\
v6img safe rules & +0.0014 & $-0.0008$ & +0.0024 \\
\bottomrule
\end{tabular}
\end{table}

\paragraph{Best-epoch versus fixed-epoch scoring.}
Best-epoch deltas for v6only over v5 (R $+0.0001$, P $+0.0020$) did not reproduce consistently at fixed epoch 24 (R $-0.0011$, P $+0.0009$). Using P for both epoch selection and evaluation creates selection optimism, and comparing arms at different epochs confounds label effects with training duration.

\paragraph{Reference circularity.}
Because R belongs to the control training-label family and P governs best-epoch selection, sign reversals between R and P (Table~\ref{tab:transfer}) indicate reference dependence rather than clinical gain.

\paragraph{Adaptive reuse of small gold sets.}
GT58 was used to design prompts, develop label rules and screen models. Re-reading, relabeling or re-splitting a reused gold set does not restore statistical independence~\citep{dwork2015reusable,cawley2010overfitting}.

\paragraph{Small cell-level uncertainty footprint.}
A locally pre-specified rule flagging training cells with averaged label in $[0.4, 0.6]$ or between-run disagreement $\ge 0.5$ marked only 150 of 34,788 training cells (0.43\%) across 132 studies. Dropping those 132 whole studies would discard 1,434 unambiguous cells, favoring per-finding loss masking over study exclusion; still, altering under 0.5\% of cells makes large macro-AUC gains from uncertainty filtering unlikely.

\paragraph{Absence of superiority is not equivalence.}
Intervals crossing zero in Tables~\ref{tab:factorial} and~\ref{tab:transfer} establish only that superiority was not shown. Equivalence claims require a prespecified margin; here, the only margin-based claim is the CoAtNet replication, whose $\pm 0.005$ margin was fixed after fold 0 and before the five new cells.

\section{Discussion}

Taken together, our challenge audit suggests a cautious, practical takeaway rather than a universal law: in this multi-label knee MRI setting, once a report labeler reaches reasonable extraction quality, additional wrapper complexity (verifiers, agentic orchestrators or higher reasoning effort) and small relabeling refinements delivered negligible or unconfirmed gains in our tests. In our leaderboard records, the displayed public scores were 0.955 for CoAtNet v5 and 0.956 for both v6only and v6img, all trained on image-and-report labels. The V1 DINOv2/RadImageNet blend scored 0.909 and a multi-model ensemble scored 0.958; the V1 blend, the CoAtNet submissions and the ensemble differed in architecture, label source and ensembling at once, so their public scores do not separate those effects.

Compute measurements on GT58 point in the same direction. Locally served Qwen3.8-27B used roughly 900 prompt tokens and 900 to 1,000 completion tokens per report (mean 32 to 38\,s per request), whereas the Sol-orchestrated harness consumed roughly 12,000 input tokens per report across parent and delegated sessions (about 13$\times$ more) without lowering error counts (Table~\ref{tab:labelers}). Starting with an inexpensive local open-weight model therefore keeps clinical text on-premise and avoids paying an order-of-magnitude compute overhead before testing whether report-level errors are even remediable.

Our follow-up experiments directly probed two open confounders while clarifying what remains untested. First, the 7-arm, 3-seed V4 control matrix shows that cross-family diversity from Qwen was not required to reproduce the observed point gain in this screen: pure 3-source temperature matching reached 54\% of \emph{combined}'s 3-seed point gain, a redundant fourth source without Qwen reached 90\% (with \emph{combined} minus \emph{redundant 4th} $+0.0015\pm 0.0051$, though wide 3-seed $t$-intervals preclude an equivalence claim), and \emph{combined} missed three of four gate criteria on seed 3. Second, the three-arm \code{DeepSeek-V4.1-Flash-1017} prompt ablation confirms that Effusion's all-FP pattern was prompt-sensitive (16 FP to 1 FP under a strict threshold, raising Effusion binary AUC to 0.807 while raising FNs to 12), yet reveals a 37/58 intermediate ``small/mild'' band (22 GT+ vs.\ 15 GT$-$) that forced binary prompting trades off rather than eliminates, whereas ordinal $\{0,1,2\}$ extraction lifts macro ROC-AUC from 0.812 to 0.843 while leaving Synovitis nearly unchanged (0.676 vs.\ 0.680).

For practitioners working under similar weak-label constraints, we recommend five safeguards: (1) audit shared-error structure and test ordinal severity prompts before scaling complex labeler wrappers; (2) test a local open-weight model early as a privacy-preserving baseline; (3) evaluate label changes with matched student runs (identical initialization, fixed epoch, at least three seeds, plus entropy-matched and redundant-source controls whenever ensemble size changes); (4) decompose pooled out-of-fold AUC into within-fold and cross-fold pairs; and (5) lock an untouched, specialist-adjudicated holdout early, keeping locally pre-specified contracts and failed runs on record.

\section{Limitations}
\label{sec:limitations}

This work has six major limitations that bound its scope:
\begin{enumerate}
\item \emph{No independent clinical or image-adjudicated holdout.} All evidence comes from one competition. GT58 contains only 58 studies (9 MCL positives) and was reused during development, creating leakage and selection bias; in V4, GT58 rows accounted for 58 of 4,407 validation studies overall (1.32\%, ranging from 7 to 18 studies or 0.81\% to 1.91\% per validation fold) and contributed to minimum-validation-masked-BCE epoch selection. R and P are weak references coupled to control labels and checkpoint selection. Confirming these findings externally requires a locked, never-reused specialist image-adjudicated holdout (e.g., 100 to 200 studies).
\item \emph{Cross-pipeline heterogeneity.} Different interventions were evaluated across DINOv2-S/14 (5-fold), RadImageNet (5-fold) and CoAtNet (3-fold) with different GT58 handling (Table~\ref{tab:pipelines}) and different label sources (report-derived teacher labels for the DINOv2 and RadImageNet tests, except that the V2 student target mixed a report teacher at 15\% weight into an image-teacher target; LLM reads of MRI montages together with the report for CoAtNet). The leaderboard blend row in Table~\ref{tab:transfer} compares prediction blends rather than retraining on changed labels. Although our 7-arm $\times$ 3-seed control matrix was matched inside DINOv2-S/14, confirming those exact teacher controls inside a single stronger pipeline (such as 3-fold CoAtNet with GT58 excluded) remains future work (Appendix~\ref{app:followup}).
\item \emph{Residual DINOv2-S/14 development bounds.} Even with 7 arms and 3 seeds (21 runs), the V4 matrix used a mostly frozen DINOv2-S/14 backbone (absolute AUCs 0.68 to 0.71), overrode training and validation teacher rows with GT58, executed the original 8 runs on \code{gpu11} in September 2026 versus the 13 added runs on \code{gpu10} in November 2026 (same TITAN RTX GPU model), selected the final epoch 12 in 60 of 105 folds (leaving open whether sharper targets partly sped convergence), and exhibited between-seed SD (0.0059 to 0.0089) large enough that all six 3-seed $t$-intervals versus \emph{base} spanned zero.
\item \emph{Unseparated reader-threshold variance inside the ordinal gray zone.} Our single-run three-arm prompt ablation showed contrasting patterns between Synovitis and prompt-sensitive severity overlap (Effusion, MCL), but separating GT58 inter-reader criteria from true report-image divergence inside the 37/58 level-1 Effusion band requires multi-reader image adjudication on a larger holdout, and the ablation was run once on \code{DeepSeek-V4.1-Flash-1017} rather than replicated across all six baseline configurations.
\item \emph{Statistical and execution bounds.} The CoAtNet replication used two seeds and V4 used three; bootstrap intervals are conditional on trained models, resample by study rather than patient, and exclude seed variance. Cell-level 696-cell McNemar tests ignore within-study correlation across the 12 findings. The CoAtNet $\pm 0.005$ margin was fixed after fold 0, the five new cells ran on a Quadro RTX 8000 rather than the RTX A6000 used for fold 0, full batch-order buffers were not stored, and the two relabeling runs shared one recorded model identifier, prompt version and input type (\code{gpt-6-astra} reading MRI montages together with the report text), so the replication does not test refinement across models or refinement of report-only labels. None of the contracts were deposited in an external public registry.
\item \emph{Provenance, code scope, and compute logging gaps.} The Commercial LLM model identifier rests on co-author documentation rather than the raw run file; the three V1 public label tables are third-party assets; the CoAtNet v5 labels came from two commercial models run through coding-agent tools, with model identifiers taken from run receipts that do not record reasoning effort, and a prompt version selected with reference to GT58; proprietary APIs may drift behind fixed names; and Qwen compute was logged on GT58 without full throughput concurrency metadata. Student training scripts and raw study-level teacher-AUC scripts depend on restricted competition file schemas and are not redistributed in the public aggregate repository. No private leaderboard or clinical deployment evaluation is reported.
\end{enumerate}

\paragraph{Data and code availability.}
The challenge data were used for research under the competition rules and the RSNA MIRA research-use agreement~\citep{rsna2026knee}. Under those terms, raw MRI images, report text, derived study-level labels and per-study predictions cannot be redistributed; researchers may request access directly through RSNA/Kaggle, and non-restricted aggregate records are available from the authors on request. During the active competition (prior to the October 22, 2026 close), two sets of competition-era labels were generated by submitting de-identified challenge data to commercial LLM inference endpoints via standard paid subscription CLI tools rather than raw third-party API relays: (1) on August 27 and August 30, 2026, de-identified free-text reports for the 58 GT58 studies were processed via OpenAI Codex (\code{gpt-5.6-sol}, \code{gpt-5.6-luna}); and (2) between October 7 and October 14, 2026, per-series MRI montages (up to 24 slices per series) paired with the de-identified report text for all 4,407 training studies were processed to build the CoAtNet v5/v6 labels using Anthropic Claude Code (\code{claude-opus-5-5}, 1,800 studies) and OpenAI Codex (\code{gpt-6-astra}, 2,607 studies, plus a 900-study second read). These competition-era runs were performed in reliance on the host's public clarification (Kaggle discussion \#733965), which stated that submitting competition data to an external LLM or API for inference for competition purposes would not by itself be treated as prohibited private sharing, subject to accessibility, minimal cost, competition rules and service terms. Because inference ran through standard paid subscription CLI accounts rather than an audited enterprise zero-data-retention API contract, account-level data retention and model-training opt-out settings were not centrally audited across all team members during the competition. No competition images or reports were sent to external commercial services for any analysis conducted after the competition closed on October 22, 2026, and all subsequent and planned label generation uses locally hosted open-weight models only. To ensure methodological transparency, verbatim LLM prompts (including the strict-Effusion and graded 3-level ablation prompts), deterministic label rules (\code{rules/weak_labels.py}, \code{rules/build_teachers_v4.py}, \code{rules/build_entropy_matched_controls.py}), aggregate analysis scripts (\code{shared_error_analysis.py}, \code{harness_comparison.py}, \code{reviewer_response_diagnostics.py}, \code{run_dgx_prompt_ablation.py}, \code{eval_dgx_prompt_ablation.py}, \code{eval_v4_controls_and_multiseed.py}), figure code, and aggregate-only JSON summaries (checked for DICOM UID and secret/key patterns with SHA-256 receipts in \code{PRIVACY_AUDIT.json}; no study-level CSVs or report text files are redistributed) are publicly available at \url{https://github.com/altakori/rsna-knee-report-pseudolabels}.

\section*{Acknowledgments}
We thank Prof.\ Namkug Kim for supervising this work and providing detailed methodological review, and Prof.\ Seungmin Lee (Asan Medical Center, Seoul) for help with labeling. We thank the Radiological Society of North America and Kaggle for organizing the challenge and providing the data.

\bibliographystyle{plain}
\bibliography{refs}

\appendix
\section{Verbatim Prompts, Label Rules, and Confirmatory Protocol}
\label{app:release}

\subsection{Verbatim LLM Report-Labeling Prompts}
\label{app:prompts}

\paragraph{Qwen3.8-27B (NVFP4 low, low repeat, and medium effort).}
System prompt:
\begin{lstlisting}
You are a careful research annotator. Return only compact JSON as {"labels":[12 binary integers]} without explanation or chain-of-thought.
\end{lstlisting}
User instruction block (appended before \texttt{REPORT:}):
\begin{lstlisting}
Read the complete knee imaging Report independently. Output exactly 12 binary labels in this fixed order:
[ACL, MCL, Medial Meniscus, Lateral Meniscus, Medial OA, Lateral OA, PF OA, Effusion, Synovitis, Baker's, Contusion, Fracture].
A bit is 1 only when that named CURRENT finding is more likely present than absent; otherwise 0. Resolve grammatical negation, uncertainty, anatomy, temporality, postoperative state, findings versus impression, and contradictions. Never infer from UID or prevalence.
ACL/MCL: current tear, partial tear, sprain, or traumatic disruption. Exclude intact ligament, degeneration/history/reconstruction alone; graft is positive only if currently injured/failed/re-torn.
Menisci: current tear, including stated recurrent/residual tear. Exclude degeneration not reaching surface, fraying/extrusion/postoperative morphology/history alone.
Medial/Lateral OA: compartment-specific tibiofemoral OA/DJD. Exclude isolated meniscal disease or focal cartilage/chondromalacia alone and do not transfer across compartments.
PF OA: patellofemoral arthrosis. Isolated focal cartilage defect/fissure or chondromalacia alone is not automatically OA.
Effusion: current intra-articular effusion, including definite small effusion. Exclude physiologic/no significant fluid, bursitis, extra-articular collections, or Baker cyst alone.
Synovitis: current synovial inflammation/hypertrophy/proliferation. Effusion or debris alone is insufficient.
Baker's: current Baker/popliteal cyst including rupture/leak. Exclude other posterior masses/bursae, history alone, or explicit absence.
Contusion: current traumatic bone contusion/bruise. Exclude nonspecific/reactive/degenerative/stress/tumor/infection marrow edema and fracture-only edema.
Fracture: current acute/active fracture including osteochondral fracture. Exclude absent, healed/old/history/deformity/osteotomy/hardware, stress reaction, or contusion alone.
Possible/equivocal findings remain 1 only if more likely present than absent. Not mentioned is 0.
\end{lstlisting}

\paragraph{GPT-5.6 Luna alone and Luna + Sol verification.}
Shared classification contract (preceded by a sole-classifier or independent Sol re-read topology instruction):
\begin{lstlisting}
You are performing a blinded research annotation of one knee MRI radiology report. You have no access to images, ground-truth labels, other predictions, or cohort label frequencies. Read the entire report independently, including Findings and Impression, and interpret anatomy, negation scope, uncertainty, temporality, prior surgery, and multilingual text. Do not use keyword-presence shortcuts. Do not provide chain-of-thought.

Return forced-binary predictions for exactly these 12 targets:
- ACL: current anterior cruciate ligament injury/tear/sprain
- MCL: current medial collateral ligament injury/tear/sprain
- Medial Meniscus: medial meniscal tear
- Lateral Meniscus: lateral meniscal tear
- Medial OA: medial tibiofemoral-compartment osteoarthritis
- Lateral OA: lateral tibiofemoral-compartment osteoarthritis
- PF OA: patellofemoral-compartment osteoarthritis
- Effusion: joint effusion
- Synovitis: synovitis
- Baker's: Baker/popliteal cyst
- Contusion: traumatic bone contusion/bone bruise, not nonspecific or degenerative marrow edema
- Fracture: current acute fracture, not healed/historical fracture alone

Important distinctions: degeneration/fraying/extrusion/postoperative change is not automatically a meniscal tear; chondromalacia or a focal cartilage defect is not automatically compartment OA; effusion, synovitis, and Baker's cyst are independent. If a target is not mentioned after reading the full report, use hard_label 0, semantic_status not_mentioned, and low confidence. For uncertain/conflicting text, still choose the more likely forced binary label but use an appropriate status and lower confidence.

Output ONLY one JSON object with a top-level key "predictions". Its value must be an object with exactly the 12 target names above. Every target value must contain: hard_label (integer 0 or 1), probability (number 0..1), semantic_status (one of positive, negative, uncertain, not_mentioned, conflict, unparseable), confidence (number 0..1). Do not include rationale, report quotations, markdown, or extra keys.
\end{lstlisting}

\paragraph{Sol-orchestrated agent harness (Sol$\rightarrow$Luna).}
Verbatim classification contract passed by the Sol parent to each single-case Luna child and checked by Sol (full orchestrator topology in \code{prompts/sol_orchestrated_harness_prompt.txt}):
\begin{lstlisting}
Interpret anatomy, negation scope, uncertainty, temporality, prior surgery, and multilingual text. A target is positive only when the report supports a current finding. Prior surgery alone does not prove current pathology. For forced binary output, uncertain current findings use hard_label=1 only when probability >=0.5; not-mentioned findings use 0. Do not provide chain-of-thought.

Targets in exact order:
ACL; MCL; Medial Meniscus; Lateral Meniscus; Medial OA; Lateral OA; PF OA; Effusion; Synovitis; Baker's; Contusion; Fracture.

Definitions:
ACL=anterior cruciate ligament tear/injury; MCL=medial collateral ligament tear/injury; Medial/Lateral Meniscus=current tear/injury; Medial OA=medial tibiofemoral osteoarthritis/degeneration; Lateral OA=lateral tibiofemoral osteoarthritis/degeneration; PF OA=patellofemoral osteoarthritis/chondromalacia/degeneration; Effusion=joint effusion; Synovitis=current synovitis; Baker's=popliteal/Baker cyst; Contusion=bone contusion/marrow edema compatible with contusion; Fracture=current fracture.

Each child's JSON and each final prediction must have top-level `predictions`, exactly 12 target names, and each target value must contain:
- `hard_label`: integer 0 or 1
- `probability`: number 0..1
- `semantic_status`: positive|negative|uncertain|not_mentioned|conflict|unparseable
- `confidence`: number 0..1
`hard_label` must equal 1 iff probability >=0.5.
\end{lstlisting}

\paragraph{Prompt-ablation variants (\texttt{DeepSeek-V4.1-Flash-1017}, Section~\ref{sec:labelers}).}
All three arms used a concise-reasoning system prompt (\texttt{You are a careful research annotator. Keep reasoning concise.} plus the JSON schema instruction). In \emph{baseline\_qwen}, the user instruction block matched the verbatim Qwen user prompt above. In \emph{strict\_effusion}, only the Effusion line of that user block was replaced with:
\begin{lstlisting}
Effusion: current moderate or large pathologic intra-articular joint effusion. Exclude physiologic, trace, minimal, tiny, small, or mild joint fluid, bursitis, extra-articular collections, or Baker cyst alone.
\end{lstlisting}
In \emph{graded\_3level}, the user instruction block used an explicit three-level ordinal schema $\{0,1,2\}$:
\begin{lstlisting}
Read the complete knee imaging Report independently. Output exactly 12 ordinal severity integers in {0, 1, 2} in this fixed order:
[ACL, MCL, Medial Meniscus, Lateral Meniscus, Medial OA, Lateral OA, PF OA, Effusion, Synovitis, Baker's, Contusion, Fracture].
Use this 3-level scale for every finding:
- 0 = explicitly absent, not mentioned, historical/healed only, or purely physiologic/normal fluid.
- 1 = trace, minimal, tiny, small, mild, borderline, possible, or equivocal current finding.
- 2 = definite moderate-to-large or unambiguous current pathological finding.
Resolve grammatical negation, uncertainty, anatomy, temporality, postoperative state, findings versus impression, and contradictions. Never infer from UID or prevalence.
ACL/MCL: current tear, partial tear, sprain, or traumatic disruption (1=mild/low-grade sprain or possible; 2=definite partial/complete tear or high-grade injury).
Menisci: current meniscal tear (1=possible/equivocal/subtle tear; 2=definite tear). Exclude isolated degeneration/fraying/extrusion alone (0).
Medial/Lateral OA: compartment-specific tibiofemoral OA/DJD (1=mild/early or possible OA; 2=definite moderate/severe OA).
PF OA: patellofemoral OA/arthrosis (1=mild/early or possible; 2=definite moderate/severe).
Effusion: intra-articular joint effusion (0=none/physiologic; 1=trace, minimal, tiny, small, or mild effusion; 2=moderate or large pathologic effusion). Exclude bursitis or Baker cyst alone.
Synovitis: synovial inflammation/hypertrophy/proliferation (1=mild/possible; 2=definite). Effusion alone is 0.
Baker's: Baker/popliteal cyst (1=small/tiny/possible; 2=definite moderate/large or ruptured).
Contusion: traumatic bone contusion/bruise (1=mild/possible/subtle; 2=definite bone contusion). Exclude degenerative/non-traumatic edema (0).
Fracture: acute/active fracture including osteochondral fracture (1=possible/subtle/nondisplaced/equivocal; 2=definite acute fracture). Exclude healed/old fracture (0).
\end{lstlisting}

\subsection{Deterministic Weak-Label and Teacher-Combination Rules}
\label{app:rules}
\begin{itemize}
\item \emph{Conservative regex extractor (\texttt{rules/weak\_labels.py}).} Extracts a binary label only when an explicit target-specific finding phrase appears inside a local sentence context. Negation is checked over the 7 preceding tokens (\texttt{no}, \texttt{not}, \texttt{without}, \texttt{negative for}, \texttt{absence of}, \texttt{absent}, \texttt{free of}). Uncertainty cues within 90 characters before or 45 characters after a match (\texttt{possible}, \texttt{possibly}, \texttt{may represent}, \texttt{cannot exclude}, \texttt{could represent}, and Chinese hedging terms) mask the cell out. Conflicting statuses within one report also fail closed (masked out).
\item \emph{V4 teacher averaging, two-sided entropy matching, and confidence weight.} On non-GT58 rows, each arm computes the arithmetic mean across available sources (requiring $\ge 2$ sources per cell); V1/V5 confidence weighting applies $\mathrm{clip}(2|y-0.5|, 0.05, 1.0)$, with official GT58 rows overriding report labels. In \code{build_entropy_matched_controls.py}, \emph{base + temp} bisects per-target logit temperature $T_t\in[0.02, 50.0]$ on clipped probabilities $p\in[10^{-4}, 1-10^{-4}]$ to match \emph{combined}'s exact per-finding mean binary entropy on the 4,349 non-GT58 rows ($T_t\in[0.761, 0.931]$ for 11 findings, $1.057$ for PF OA); \emph{base + LS(0.05)} applies $0.95\,p + 0.025$; and \emph{redundant 4th} computes mean(parser, Claude, Sol, Harness).
\item \emph{Cell-level uncertainty flag (Section~\ref{sec:pitfalls}).} Flags a training cell when its two-run average lies in $[0.4, 0.6]$ or the absolute disagreement between runs is $\ge 0.5$ (150/34,788 cells, 0.43\%).
\end{itemize}

\subsection{Remaining External Confirmatory Protocol}
\label{app:followup}
While the prompt ablation and 7-arm $\times$ 3-seed DINOv2 control matrix executed in Sections~\ref{sec:labelers} and~\ref{sec:factorial} directly probed the within-pipeline entropy, redundancy and prompt-threshold confounders, two external validation steps remain for future work:
\begin{enumerate}
\item \emph{Locked specialist image-adjudicated holdout:} Independently adjudicate 100 to 200 non-GT58 studies (excluding duplicate report hashes, stratified so rare findings such as MCL and Fracture have $\ge 25$ positives) using two MSK radiologists and an adjudicator blind to reports and model predictions, recording inter-reader Cohen's $\kappa$ per finding to measure the true image-reference noise floor directly (especially inside the level-1 Effusion band).
\item \emph{Unified single-pipeline confirmation:} Re-run the 7-arm teacher matrix (plus ordinal-derived soft teachers) inside a single competitive pipeline (3-fold CoAtNet, GT58 excluded from training, fixed epoch 24, $\ge 5$ training seeds) under an externally registered protocol (e.g., OSF) evaluated strictly via within-fold macro AUC on the locked specialist holdout.
\end{enumerate}

\end{document}